\documentclass[preprintnumbers,amsmath,amssymb,superscriptaddress]{revtex4-2}

\usepackage{graphicx,subcaption}% Include figure files
\usepackage{dcolumn}% Align table columns on decimal point
\usepackage{bm}% bold math

\usepackage{multirow}
\usepackage{makecell}
\usepackage[colorlinks=true,linktocpage=true,linkcolor=blue,citecolor=blue]{hyperref}

\graphicspath{{figures/}}
\newcommand{\MeV}{\mathrm{MeV}}
\newcommand{\fm}{\mathrm{fm}}
\newcommand{\eqq}{\exp_q}
\newcommand{\lnq}{\ln_q}
\newcommand{\dd}{\mathrm{d}}

\begin{document}

\title{Nucleon Properties in a Nonextensive Medium}

\author{Sixuan Wu}
\affiliation{State Key Laboratory of Nuclear Physics and Technology, Institute of Quantum Matter, South China Normal University, Guangzhou 510006, China.}
\affiliation{South China Center for Theoretical Particle and Nuclear Physics, NSFC and South China Normal University, Guangzhou 510006, China.}
\affiliation{Key Laboratory of Atomic and Subatomic Structure and Quantum Control (MOE), Guangdong-Hong Kong Joint Laboratory of Quantum Matter, Guangzhou 510006, China.}
\affiliation{Guangdong Basic Research Center of Excellence for Structure and Fundamental Interactions of Matter, Guangdong Provincial Key Laboratory of Nuclear Science, Guangzhou 510006, China.}

\author{Shurong Pan}
\affiliation{State Key Laboratory of Nuclear Physics and Technology, Institute of Quantum Matter, South China Normal University, Guangzhou 510006, China.}
\affiliation{South China Center for Theoretical Particle and Nuclear Physics, NSFC and South China Normal University, Guangzhou 510006, China.}
\affiliation{Key Laboratory of Atomic and Subatomic Structure and Quantum Control (MOE), Guangdong-Hong Kong Joint Laboratory of Quantum Matter, Guangzhou 510006, China.}
\affiliation{Guangdong Basic Research Center of Excellence for Structure and Fundamental Interactions of Matter, Guangdong Provincial Key Laboratory of Nuclear Science, Guangzhou 510006, China.}

\author{Zhongtao Wang}
\affiliation{State Key Laboratory of Nuclear Physics and Technology, Institute of Quantum Matter, South China Normal University, Guangzhou 510006, China.}
\affiliation{South China Center for Theoretical Particle and Nuclear Physics, NSFC and South China Normal University, Guangzhou 510006, China.}
\affiliation{Key Laboratory of Atomic and Subatomic Structure and Quantum Control (MOE), Guangdong-Hong Kong Joint Laboratory of Quantum Matter, Guangzhou 510006, China.}
\affiliation{Guangdong Basic Research Center of Excellence for Structure and Fundamental Interactions of Matter, Guangdong Provincial Key Laboratory of Nuclear Science, Guangzhou 510006, China.}

\author{Ke-Ming Shen}\email{shen_keming@ecut.edu.cn}
\affiliation{School of Science, East China University of Technology, Nanchang 330013, China.}

\author{Hui Zhang}\email{Mr.zhanghui@m.scnu.edu.cn}
\affiliation{State Key Laboratory of Nuclear Physics and Technology, Institute of Quantum Matter, South China Normal University, Guangzhou 510006, China.}
\affiliation{South China Center for Theoretical Particle and Nuclear Physics, NSFC and South China Normal University, Guangzhou 510006, China.}
\affiliation{Guangdong Basic Research Center of Excellence for Structure and Fundamental Interactions of Matter, Guangdong Provincial Key Laboratory of Nuclear Science, Guangzhou 510006, China.}

\date{\today}

%%%%%%%%%%%%%%%%
\begin{abstract}

We study a nucleon in a nonextensive medium using a two-flavor quark--meson
model. The nucleon is described as a three-valence-quark hedgehog soliton
coupled to self-consistent chiral fields, with Tsallis statistics used for
the thermal quark and antiquark contributions. Over the ranges studied,
increasing the temperature or quark chemical potential lowers the soliton
mass and increases the root-mean-square radius of its valence-quark
distribution. Both changes are more pronounced at larger values of the
nonextensivity parameter $q$. At $T=100\,\MeV$ and $\mu=300\,\MeV$, increasing
$q$ from 1 to 1.2 lowers the mass from about $1.07$ to $1.00\,\mathrm{GeV}$
and increases the radius from about $0.75$ to $0.81\,\fm$. In the temperature
scan at $\mu=300\,\MeV$, the threshold for three separated constituent
quarks falls faster than the soliton mass. The gap to this threshold remains
positive and is reduced by heating and by increasing $q$. Thus the lighter,
more diffuse soliton remains bound against three-quark dissociation with a
smaller energy margin.

\end{abstract}

\maketitle

\section{Introduction}
\label{sec:intro}

The effective degrees of freedom of strongly interacting matter depend on
temperature and baryon density. At low temperature and low baryon density,
matter exists as ordinary nuclear matter with nucleons as its building blocks.
At the high temperatures reached in relativistic heavy-ion collisions,
strongly interacting matter can form a quark--gluon plasma
\cite{BraunMunzinger2026}. Lattice quantum chromodynamics (QCD) calculations
establish a thermal crossover at vanishing baryon chemical potential
\cite{Aoki2006}. Studies using strangeness observables estimate its location
at moderate baryon chemical potentials \cite{Borsanyi2026}. In the hadronic
regime, nucleons interact with the surrounding medium, which can change their
energy and redistribute their valence quarks. The in-medium mass and
root-mean-square radius quantify changes in the nucleon's energy and spatial
extent \cite{Mao:2013qu,Weng2025}. The sign problem limits direct lattice
calculations at large real baryon chemical potential
\cite{deForcrand:2009zkb}. Effective chiral models describe the response of
nucleons in this regime by coupling their valence quarks to meson fields that
adjust self-consistently to the medium.

The two-flavor quark--meson model describes spontaneous chiral symmetry
breaking through scalar and pseudoscalar meson fields
\cite{Gell-Mann:1960mvl,Scavenius:2000qd}. Its hedgehog soliton represents
the nucleon as three valence quarks coupled to a localized meson
configuration \cite{Birse:1984loi}. Previous studies embedded this soliton
in a thermal quark medium and evaluated its mass by subtracting the energy
of the homogeneous background \cite{Mao:2013qu,Zhang:2015vva}.
\citet{Weng2025} found that Gaussian meson fluctuations increase the
soliton radius and can produce a nonmonotonic mass in some regions of
the temperature--chemical-potential plane.

Tsallis statistics provides a one-parameter deformation of
Boltzmann--Gibbs (BG) statistics \cite{Tsallis:1987eu}.
For $q>1$, the $q$-exponential has a power-law tail at large negative argument.
Tsallis-type functions have been used to describe hadron transverse-momentum
spectra \cite{Cleymans2012,ALICE2021}, and in some statistical models $q-1$
is related to fluctuations of a distribution parameter \cite{Wilk:1999dr}.
Nonextensive treatments of the linear sigma model and other QCD-inspired
models have examined chiral restoration and bulk thermodynamics
\cite{Shen:2017etj,Singh:2024pwv,Qin:2025xvw,Ahmed2026,Liu2026}.

Here we examine how Tsallis thermal weights affect the mass, radius, and
binding of a mean-field soliton. We vary $q$ as a phenomenological input
to the quark and antiquark contributions to the grand potential that
determines the chiral fields. To assess binding, we compare the soliton
mass with the energy of three separated constituent quarks in the same
medium, since that threshold also changes with $T$, $\mu$, and $q$.

The remainder of this paper is organized as follows. Section~\ref{sec:model}
introduces the quark--meson model, the nonextensive thermal background, and
the soliton equations and observables. Section~\ref{sec:results} presents
and discusses the numerical results for the soliton mass, radius, and binding
gap. Section~\ref{sec:conclusions} summarizes our findings and outlines
directions for future work.

\section{Model}
\label{sec:model}

\subsection{Two-flavor quark--meson model}

We use natural units, $\hbar=c=k_{\mathrm B}=1$. The Lagrangian is
\begin{align}
  \mathcal L={}&
  \bar\psi\!\left[i\gamma^\alpha\partial_\alpha+
       g\bigl(\sigma+i\gamma_5\boldsymbol{\tau}\cdot\boldsymbol{\pi}\bigr)
       \right]\!\psi
  +\tfrac12(\partial_\alpha\sigma)(\partial^\alpha\sigma)
  \notag\\
  &+\tfrac12\partial_\alpha\boldsymbol{\pi}\cdot
       \partial^\alpha\boldsymbol{\pi}
  -U(\sigma,\boldsymbol{\pi}),
  \label{eq:lagrangian}\\
  U(\sigma,\boldsymbol{\pi})={}&
  \frac{\lambda}{4}(\sigma^2+\boldsymbol{\pi}^2-v_0^2)^2+H\sigma .
  \label{eq:potential}
\end{align}
Here $\psi=(u_{\mathrm f},d_{\mathrm f})^{\mathsf T}$ is the light-quark
isodoublet, $\sigma$ is an isoscalar, $\boldsymbol{\pi}$ is the pion
isotriplet, and $\boldsymbol{\tau}$ denotes the isospin Pauli matrices.
The explicit symmetry-breaking term $H\sigma$ selects the tree-level vacuum
$(\sigma,\boldsymbol{\pi})=(-f_\pi,\boldsymbol{0})$, where
$H=f_\pi m_\pi^2$ and $v_0^2=f_\pi^2-m_\pi^2/\lambda$.
We use $f_\pi=93\,\MeV$, $m_\pi=138\,\MeV$, and $m_\sigma=1200\,\MeV$.
The tree-level relation $m_\sigma^2=m_\pi^2+2\lambda f_\pi^2$ gives
$\lambda\simeq82.1$. The quoted Yukawa coupling $g=5.28$
\cite{Zhang:2015vva} gives the tree-level vacuum quark mass
$g f_\pi\simeq491\,\MeV$, consistent with the plotted low-temperature
three-quark threshold near $1.47\,\mathrm{GeV}$.
% Confirm g against the original run configuration. Using M_q=500 MeV exactly
% with f_pi=93 MeV would give g=5.3763, whereas the source also quotes g=5.28.

\subsection{Nonextensive thermal background}
\label{sec:potential}

Let $T$ be the temperature and $\mu$ the common quark chemical potential
for both light flavors. In this setup the baryon chemical potential is
$\mu_{\mathrm B}=3\mu$. The Tsallis functions are
\begin{equation}
  \eqq(x)=[1+(1-q)x]^{1/(1-q)}, \qquad
  \lnq(x)=\frac{x^{1-q}-1}{1-q},
  \label{eq:tsallis}
\end{equation}
on the domains $1+(1-q)x>0$ and $x>0$, respectively.
Their $q\to1$ limits are the ordinary exponential and logarithm.
Following the mode-by-mode prescription used for nonextensive
quark thermodynamics \cite{Shen:2017etj,Shen:2017qwo}, we write
\begin{align}
  \Omega_q(\sigma,\boldsymbol{\pi};T,\mu)
   &=U(\sigma,\boldsymbol{\pi})+\Omega_{\rm vac}(m)
      +\Omega_q^{\rm th}(m;T,\mu),
      \label{eq:grand-potential}\\
  \Omega_q^{\rm th}(m;T,\mu)
   &=-d_q T\int \frac{\dd^3p}{(2\pi)^3}
       \sum_{s=\pm1}\lnq\!\left[
       1+\eqq\!\left(-\frac{E_p-s\mu}{T}\right)\right],
       \qquad T>0 ,
       \label{eq:thermal-potential}\\
  E_p&=\sqrt{\boldsymbol p^2+m^2},\qquad
  m^2=g^2(\sigma^2+\boldsymbol{\pi}^2).
  \label{eq:dispersion}
\end{align}
The degeneracy $d_q=2N_fN_c=12$ counts spin, flavor, and color. The two
values of $s$ represent quarks and antiquarks. At $q=1$,
Eq.~\eqref{eq:thermal-potential} gives the standard fermionic thermal
contribution. For $q>1$, the thermal deformation changes the weighting
of quark modes that enter the potential and its field derivatives.

The formal vacuum term $\Omega_{\rm vac}(m)=-d_q\int
\dd^3p\,E_p/(2\pi)^3$ is field dependent and ultraviolet divergent.
Its treatment requires specifying how the vacuum loop is regularized and
how $U$ is calibrated, or using a potential calibrated with the loop
omitted \cite{Tripathi2026}. For $q>1$ and $T>0$, the real branch of the
$q$-exponential in Eq.~\eqref{eq:thermal-potential} requires
$1+(q-1)(E_p-s\mu)/T>0$. For example, at $q=1.2$, $T=40\,\MeV$,
and $\mu=300\,\MeV$, this restricts quark modes to $E_p>100\,\MeV$.
Any modes at or below this energy require a separate prescription. The
vacuum-loop treatment, the handling of any modes outside the real domain,
and the implementation at $T=0$ remain to be documented for the numerical
results below.

\subsection{Soliton equations and static observables}
\label{sec:soliton}

At fixed $(T,\mu,q)$ the soliton is embedded in a uniform medium with
$\boldsymbol{\pi}=\boldsymbol 0$. Its asymptotic scalar field $\sigma_v$
is fixed by the minimum of the corresponding homogeneous potential
$\Omega_q(\sigma,\boldsymbol 0;T,\mu)$. In the soliton interior the local
fields enter the same potential. For the hedgehog ansatz
\cite{Birse:1984loi,Zhang:2014wta},
\begin{equation}
  \sigma(\boldsymbol r)=\sigma(r),\qquad
  \boldsymbol{\pi}(\boldsymbol r)=\hat{\boldsymbol r}\,\pi(r),\qquad
  \phi(\boldsymbol r,t)=e^{-i\epsilon t}
     \begin{pmatrix}
       u(r)\\ i\,\boldsymbol{\sigma}_{\rm spin}\cdot
         \hat{\boldsymbol r}\,v(r)
     \end{pmatrix}\chi .
  \label{eq:hedgehog}
\end{equation}
Here $\phi$ is the lowest valence orbital with eigenvalue $\epsilon$,
occupied by $N=3$ quarks of distinct colors. The spin--isospin spinor
$\chi$ satisfies $(\boldsymbol{\sigma}_{\rm spin}+
\boldsymbol{\tau})\chi=0$. The radial functions obey
\begin{subequations}
\label{eq:radial}
\begin{align}
  u' &=-(\epsilon-g\sigma)v-g\pi u,\\
  v' &=-(2/r-g\pi)v+(\epsilon+g\sigma)u,\\
  \sigma''+\frac{2}{r}\sigma'+Ng(u^2-v^2)
     &=\frac{\partial\Omega_q}{\partial\sigma},\\
  \pi''+\frac{2}{r}\pi'-\frac{2\pi}{r^2}+2Nguv
     &=\frac{\partial\Omega_q}{\partial\pi}.
\end{align}
\end{subequations}
Primes denote radial derivatives. Regularity at the origin and localization
in the medium require
\begin{align}
  v(0)&=0,\qquad \sigma'(0)=0,\qquad \pi(0)=0,\\
  u(\infty)&=v(\infty)=0,\qquad
  \sigma(\infty)=\sigma_v,\qquad \pi(\infty)=0 .
\end{align}
The orbital is normalized as $4\pi\int_0^\infty r^2(u^2+v^2)\,\dd r=1$.
The vacuum soliton follows from the same radial equations with $U$ and
the tree-level boundary value $\sigma_v=-f_\pi$.
% Confirm the phase branch used near coexistence and specify the boundary-value
% solver, radial extent, tolerance, and convergence checks from the original runs.

The static soliton mass $M_B$ is defined by subtracting the homogeneous
background at the same $(T,\mu,q)$ \cite{Zhang:2015vva}.
The mass and root-mean-square radius are
\begin{align}
  M_B={}&N\epsilon+4\pi\int_0^\infty r^2\,\dd r\,
     \left[\frac{\sigma'^2+\pi'^2}{2}+\frac{\pi^2}{r^2}
     +\Delta\Omega_q(r)\right],
     \label{eq:mass}\\
  \Delta\Omega_q(r)={}&\Omega_q(\sigma(r),\pi(r);T,\mu)
     -\Omega_q(\sigma_v,0;T,\mu),\notag\\
  R^2={}&4\pi\int_0^\infty r^4(u^2+v^2)\,\dd r .
     \label{eq:radius}
\end{align}
The subtraction removes the constant far-field contribution to the spatial
integral. Equation~\eqref{eq:radius} measures the spatial extent of the
normalized valence-quark density in the hedgehog.
We define the binding gap relative to three separated constituent quarks in
the same background,
\begin{equation}
  M_q=g|\sigma_v|,\qquad
  \Delta_{\rm bind}=3M_q-M_B .
  \label{eq:gap}
\end{equation}
A positive $\Delta_{\rm bind}$ indicates that the soliton lies below this
breakup threshold in the model.

\section{Results and discussion}
\label{sec:results}

\begin{figure}[!htbp]
  \centering
  \begin{subfigure}[t]{0.49\linewidth}
    \centering
    \includegraphics[width=\linewidth]{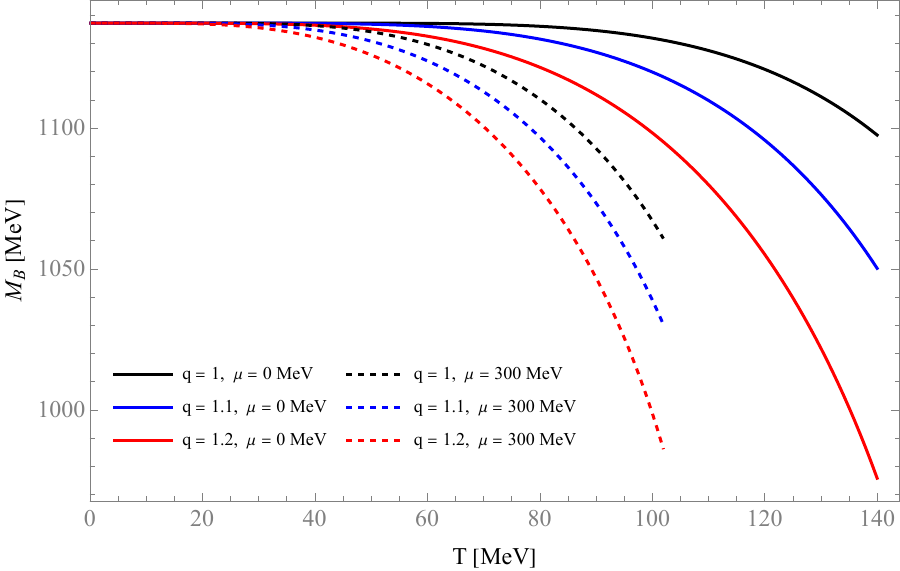}
    \caption{}
  \end{subfigure}
  \hfill
  \begin{subfigure}[t]{0.49\linewidth}
    \centering
    \includegraphics[width=\linewidth]{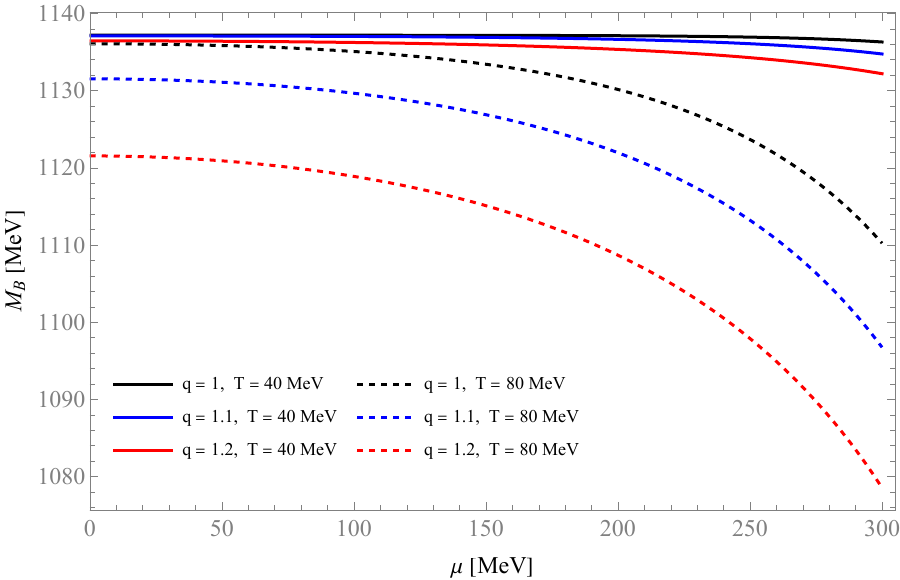}
    \caption{}
  \end{subfigure}
  \caption{Soliton mass $M_B$. (a) Temperature dependence for $\mu=0$
  (solid) and $300\,\MeV$ (dotted). (b) Quark chemical-potential dependence
  for $T=40$ (solid) and $80\,\MeV$ (dotted). Black, blue, and red denote
  $q=1$, 1.1, and 1.2, respectively.}
  \label{fig:mass}
\end{figure}

\begin{figure}[!htbp]
  \centering
  \begin{subfigure}[t]{0.49\linewidth}
    \centering
    \includegraphics[width=\linewidth]{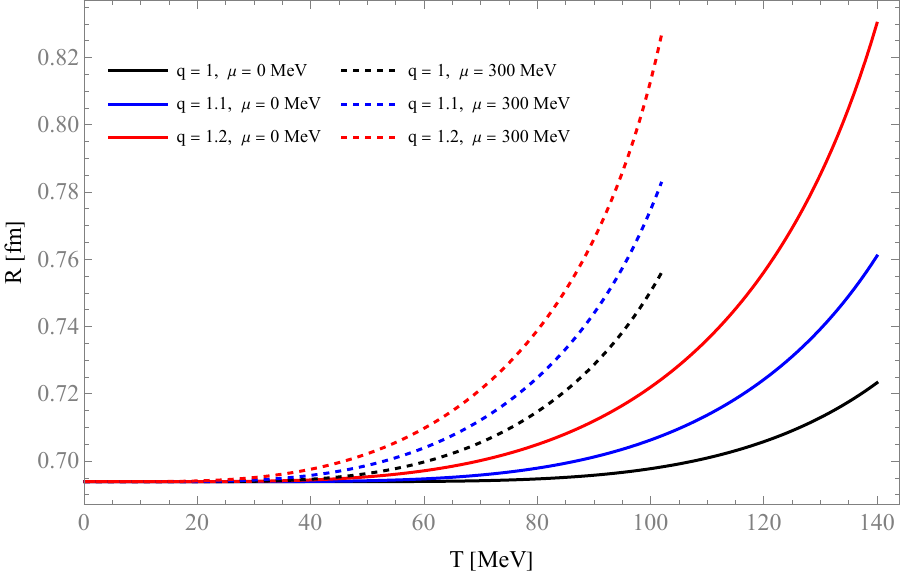}
    \caption{}
  \end{subfigure}
  \hfill
  \begin{subfigure}[t]{0.49\linewidth}
    \centering
    \includegraphics[width=\linewidth]{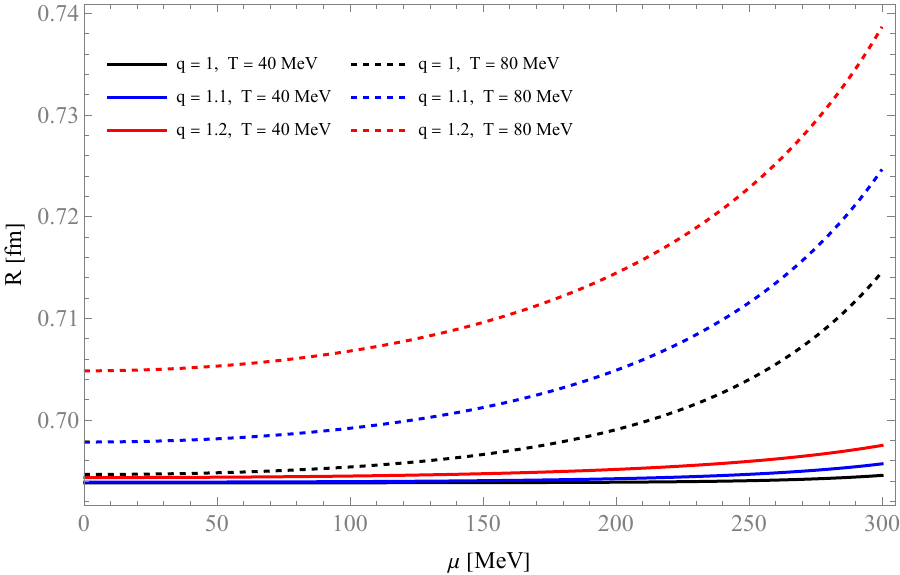}
    \caption{}
  \end{subfigure}
  \caption{Root-mean-square valence-quark radius $R$.
  (a) Temperature dependence for $\mu=0$ (solid) and $300\,\MeV$ (dotted).
  (b) Quark chemical-potential dependence for $T=40$ (solid) and
  $80\,\MeV$ (dotted). The colors follow Fig.~\ref{fig:mass}.}
  \label{fig:radius}
\end{figure}

\begin{figure}[!htbp]
  \centering
  \begin{subfigure}[t]{0.49\linewidth}
    \centering
    \includegraphics[width=\linewidth]{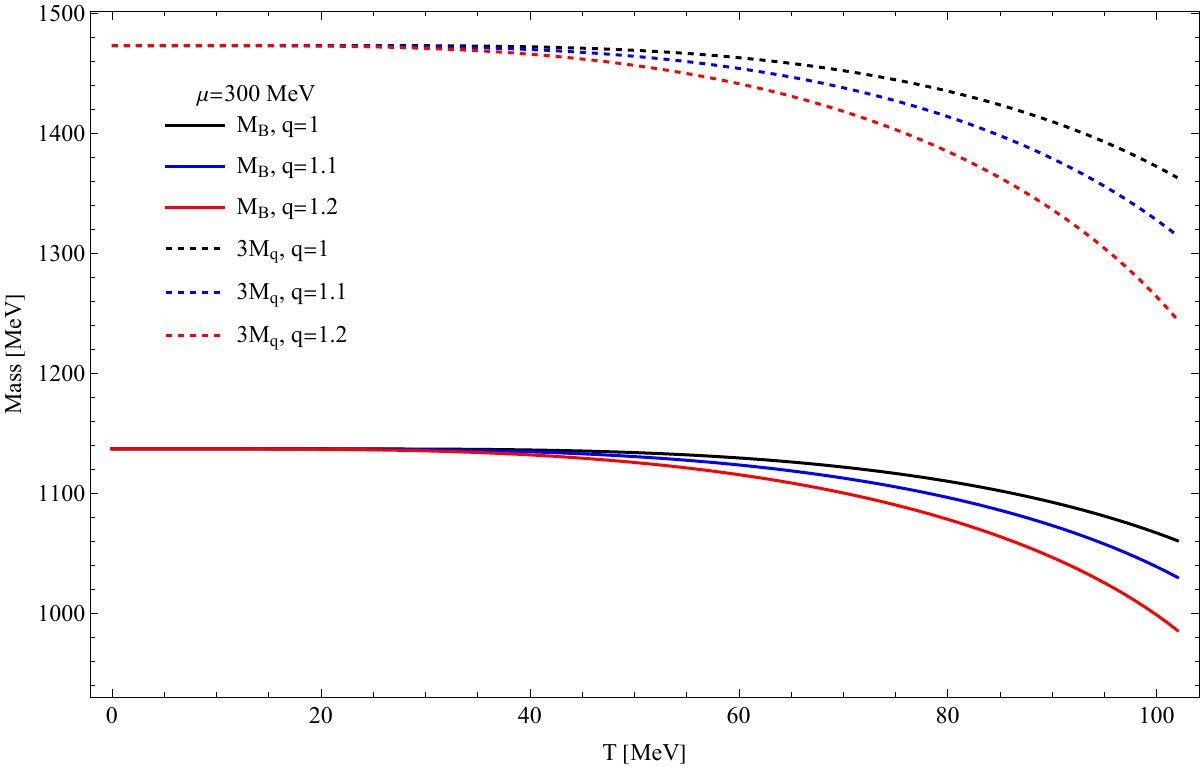}
    \caption{}
  \end{subfigure}
  \hfill
  \begin{subfigure}[t]{0.49\linewidth}
    \centering
    \includegraphics[width=\linewidth]{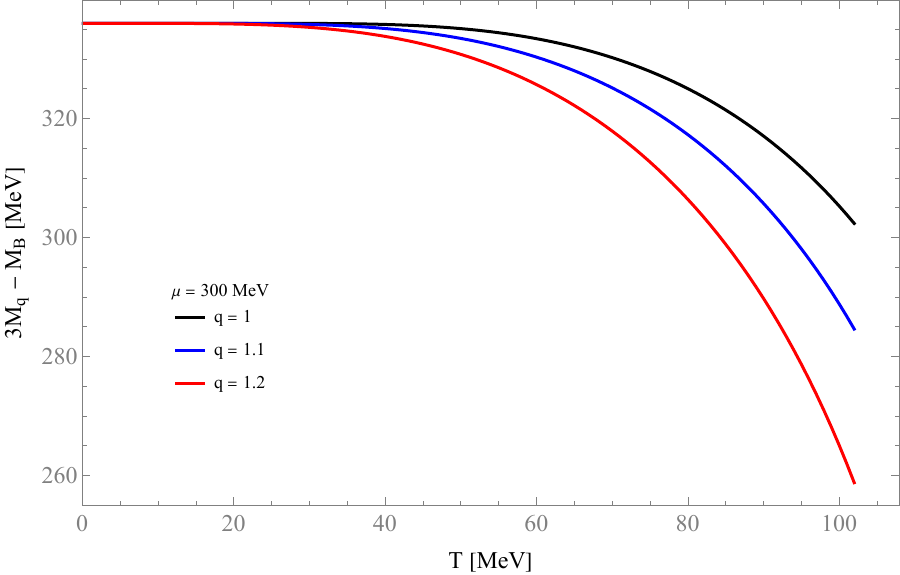}
    \caption{}
  \end{subfigure}
  \caption{Binding at $\mu=300\,\MeV$.
  (a) Soliton mass $M_B$ (solid) and three-constituent-quark threshold
  $3M_q$ (dotted). (b) Binding gap $\Delta_{\rm bind}=3M_q-M_B$.
  The colors follow Fig.~\ref{fig:mass}.}
  \label{fig:binding}
\end{figure}

To examine how nonextensivity affects nucleon structure and binding, we
follow the soliton mass $M_B$, the root-mean-square valence-quark radius
$R$, and the gap to the three-quark threshold as $T$, $\mu$, and $q$ vary.
All calculations use the three-valence-quark configuration and the model
parameters of Sec.~\ref{sec:model}. Since the microscopic origin of $q$
in this medium remains open, the temperature and chemical-potential scans
use three representative values, $q=1$, 1.1, and 1.2, with $q=1$ as the BG
reference. These values correspond to black, blue, and red curves in
Figs.~\ref{fig:mass}, \ref{fig:radius}, and \ref{fig:binding}, respectively.

We begin with the soliton mass and radius shown in Figs.~\ref{fig:mass}
and \ref{fig:radius}, respectively.
Panels (a) vary $T$ at $\mu=0$ (solid) and $300\,\MeV$
(dotted). Panels (b) vary $\mu$ at $T=40$ (solid) and $80\,\MeV$
(dotted).
At the low-temperature end of Figs.~\ref{fig:mass}(a) and
\ref{fig:radius}(a), the curves nearly overlap. As the temperature rises,
the mass falls and the radius grows. For either chemical potential,
increasing $q$ enhances both changes, and the curves separate more clearly
toward the high-temperature end. At a fixed $q$, both changes become
apparent at lower temperatures for $\mu=300\,\MeV$ than for $\mu=0$
over the common temperature range.

In Figs.~\ref{fig:mass}(b) and \ref{fig:radius}(b), increasing $\mu$ has
little effect on either observable at $T=40\,\MeV$. At $T=80\,\MeV$,
the mass curves bend downward and the radius curves bend upward as
$\mu$ increases, with the largest changes at $q=1.2$. For this value of
$q$, raising $\mu$ from 0 to $300\,\MeV$ lowers $M_B$ from about $1.11$
to $1.08\,\mathrm{GeV}$ and raises $R$ from about $0.715$ to $0.739\,\fm$,
as read from the two panels.

\begin{figure}[!htbp]
  \centering
  \begin{subfigure}[t]{0.49\linewidth}
    \centering
    \includegraphics[width=\linewidth]{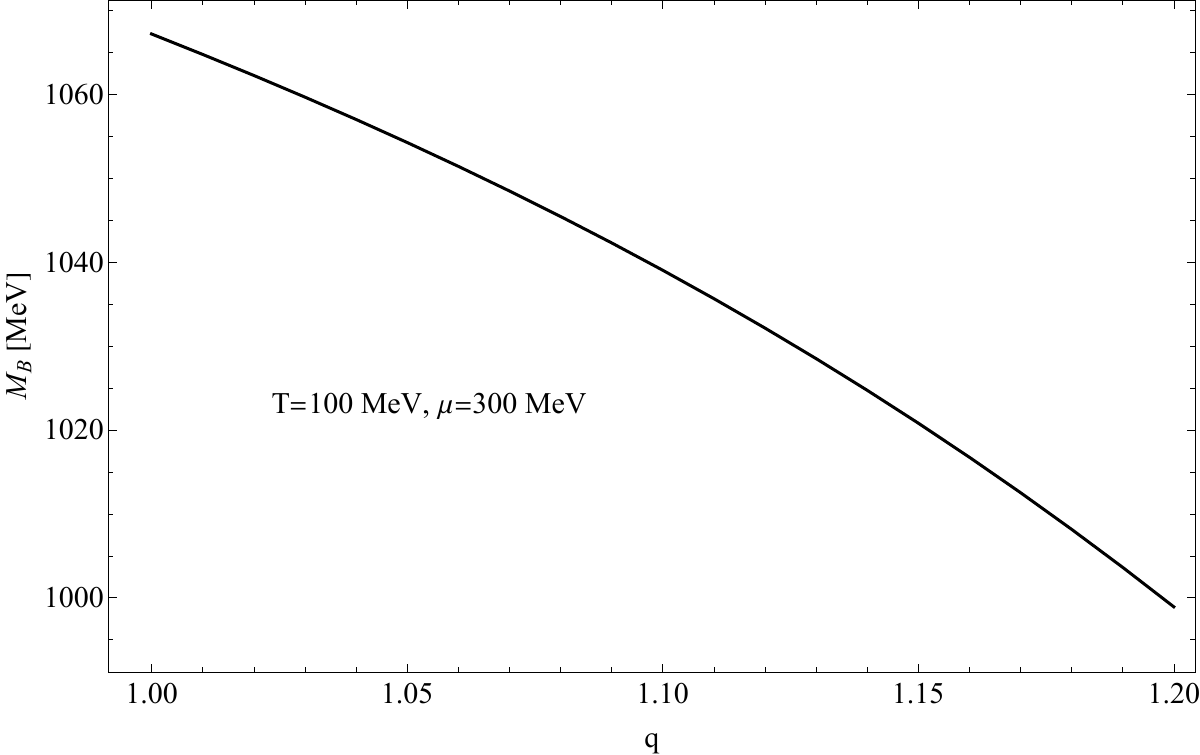}
    \caption{}
  \end{subfigure}
  \hfill
  \begin{subfigure}[t]{0.49\linewidth}
    \centering
    \includegraphics[width=\linewidth]{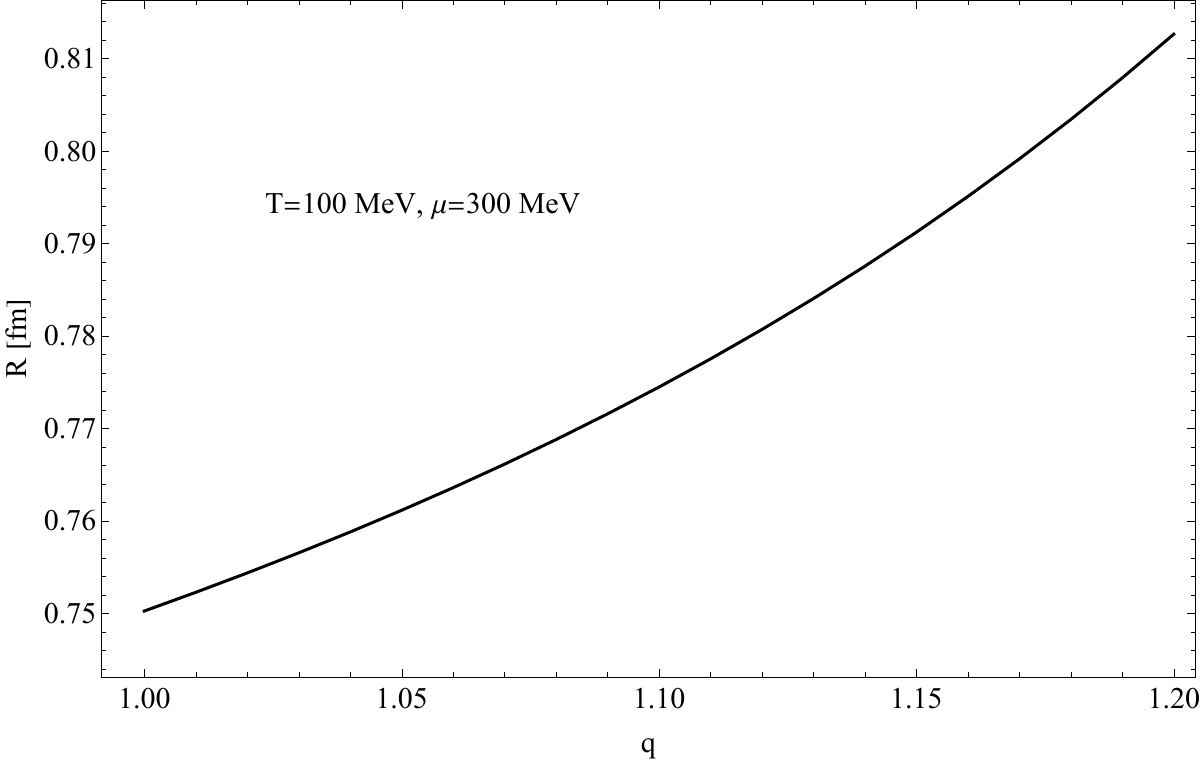}
    \caption{}
  \end{subfigure}
  \caption{Dependence of (a) the soliton mass $M_B$ and (b) the
  root-mean-square radius $R$ on $q$ at $T=100\,\MeV$ and
  $\mu=300\,\MeV$.}
  \label{fig:q}
\end{figure}

Figure~\ref{fig:q} varies $q$ at fixed $T=100\,\MeV$ and
$\mu=300\,\MeV$. This comparison is at fixed chemical potential, so the
quark density of the homogeneous medium can vary with $q$. As $q$ rises
from 1 to 1.2, the mass decreases from approximately $1.07$ to
$1.00\,\mathrm{GeV}$ in panel (a), and the radius increases from
approximately $0.75$ to $0.81\,\fm$ in panel (b). To see how the mass
reduction affects binding, we next compare it with the shift in the
breakup threshold.

Figure~\ref{fig:binding}(a) compares the soliton mass (solid curves)
with the energy of three separated constituent quarks, $3M_q$
(dotted curves), at $\mu=300\,\MeV$. Both energies decrease with
temperature, and the threshold falls faster than the soliton mass.
Figure~\ref{fig:binding}(b) shows the resulting binding gap
$\Delta_{\rm bind}=3M_q-M_B$. Heating or increasing $q$ narrows the gap.
Near $T=100\,\MeV$, it is about $300\,\MeV$ for $q=1$ and $260\,\MeV$
for $q=1.2$. At the same temperature and chemical potential, the larger
radius in Fig.~\ref{fig:q}(b) indicates a more diffuse valence-quark
distribution. The smaller gap shows weaker binding against dissociation
into three constituent quarks. The gap stays positive throughout the
temperature scan at $\mu=300\,\MeV$.

The curves for different values of $q$ separate more clearly at higher
temperatures, consistent with $q$ entering the model through the thermal
contribution to the grand potential. Changing the thermal weights shifts
both the homogeneous minimum and the field derivatives in the soliton
equations. Through the Yukawa coupling, the altered meson profiles can
shift valence-quark probability toward larger radii.

The fall in $3M_q$ in Fig.~\ref{fig:binding}(a) reflects a decrease in
$|\sigma_v|$, consistent with partial restoration of chiral symmetry
\cite{Shen:2017etj,Singh:2024pwv}. At fixed valence eigenenergy, a lower
constituent-quark mass outside the soliton favors a more slowly decaying
wave-function tail. This provides a possible explanation for the larger
radius. Its contribution depends on how the eigenenergy and the full
radial density change in the self-consistent solution. Casimir--Lifshitz
repulsion provides a qualitative analogy for expansion, as discussed
for swelling induced by Gaussian meson fluctuations
\cite{Weng2025,Munday:2009fgb}.

The breakup threshold follows the bulk field through $M_q=g|\sigma_v|$.
The soliton mass also depends on the valence eigenenergy and the energy of
the localized meson configuration. As the bulk field weakens in
Fig.~\ref{fig:binding}, the energy of the separated quarks decreases by
more than the soliton mass, reducing the energy gained by localizing them.

\section{Summary and Outlook}
\label{sec:conclusions}

To summarize, we have studied the mass, radius, and binding of a nucleon
by embedding a three-valence-quark hedgehog soliton in a Tsallis-deformed
quark--meson medium. In the ranges studied, a larger $q$ amplifies the
decrease in mass and the increase in radius with temperature or quark
chemical potential. The same changes occur when $q$ is varied at fixed
$T$ and $\mu$.

The radial expansion obtained here by reweighting thermal modes at mean
field also occurs in calculations with explicit Gaussian meson fluctuations
\cite{Weng2025}. In those calculations, the expansion can accompany a
nonmonotonic mass. Comparing the two approaches at matched model parameters
and medium conditions would help distinguish the effects of thermal
reweighting and explicit fluctuations.

For the temperature scan at $\mu=300\,\MeV$, the positive binding gap
shows that the soliton is energetically favored over three separated
constituent quarks. The narrowing of that gap with increasing $T$ or $q$
quantifies the weakening of binding against this channel. Locating the
onset of dissociation would require extending the scan to see whether the
gap closes while a localized solution still exists.

The mass, radius, and binding gap provide a baseline for comparing how
effective models describe a nucleon as the surrounding chiral field
weakens. At matched $T$ and $\mu$, the valence eigenenergy and radial
density can be extracted from the soliton solutions to test whether the
increase in radius comes mainly from a longer tail. Comparing these
quantities with calculations that treat meson or quark fluctuations
explicitly would help establish which changes a phenomenological $q$
can describe \cite{Weng2025,Xia2026}. The sensitivity of these trends to
the fermion vacuum contribution and the implementation of the finite-$\mu$
Tsallis weights also warrants testing.

\section*{Acknowledgements}

HZ acknowledges the National Natural Science Foundation of China (Grants No. 12675175, 12635009 and 12647103).
KMS acknowledges the Innovative Platform for Quark
Matter Science and Advanced Detection Technology funded under the
Ministry of Education's ``Two-New" Initiative (No. QLPL2026P01).

\section*{Conflict of interest}

The authors declare no known competing financial interests or personal
relationships that could have appeared to influence the work reported
in this paper.

\bibliography{refs}

\end{document}